\documentclass[letterpaper,10pt]{article} 

\usepackage{opticameet3} 

\newcommand\authormark[1]{\textsuperscript{#1}}

\usepackage{amsmath,amssymb}
\usepackage[colorlinks=true,bookmarks=false,citecolor=blue,urlcolor=blue]{hyperref} 

\usepackage{graphicx, array, amssymb, psfrag, graphics, setspace, stfloats, psfrag}

\usepackage[toc,abbreviations,nonumberlist,nogroupskip,nopostdot]{glossaries-extra}
\glssetcategoryattribute{general}{glossdesc}{firstuc}
\glssetcategoryattribute{abbreviation}{glossdesc}{title}

\newglossary*{nomenclature}{Nomenclature}

\newabbreviation{ISI}{ISI}					{inter-symbol interference}
\newabbreviation{DAC}{DAC}					{digital-to-analog converter}
\newabbreviation{ADC}{ADC}					{analog-to-digital converter}
\newabbreviation{DSP}{DSP}					{Digital signal processing}
\newabbreviation{TX}{TX}					{transmitter}
\newabbreviation{RX}{RX}					{receiver}
\newabbreviation{PSK}{PSK}					{phase shift keying}
\newabbreviation{QAM}{QAM}					{quadrature-amplitude modulation}
\newabbreviation{FEC}{FEC}					{forward error correction}
\newabbreviation{SOP}{SOP}					{state-of-polarization}
\newabbreviation{FF}{FF}					{feed-forward}
\newabbreviation{FFEQ}{FFEQ}				{feed-forward equalizer}
\newabbreviation{BER}{BER}					{bit error rate}
\newabbreviation{SNR}{SNR}					{signal-to-noise ratio}
\newabbreviation{RSNR}{RSNR}				{required SNR}
\newabbreviation{SNDR}{SNDR}				{signal-to-noise-and-distortion ratio}
\newabbreviation{SFDR}{SFDR}				{spurious free dynamic range}
\newabbreviation{RC}{RC}					{raised cosine}
\newabbreviation{RRC}{RRC}					{root raised cosine}
\newabbreviation{ENOB}{ENOB}				{effective number of bits}
\newabbreviation{GD}{GD}					{group delay}
\newabbreviation{CMD}{CMD}					{chromatic dispersion}
\newabbreviation{PMD}{PMD}					{polarization mode dispersion}
\newabbreviation{PDL}{PDL}					{polarization dependent loss}
\newabbreviation{ASE}{ASE}					{amplified spontaneous emission}
\newabbreviation{LMS}{LMS}					{least mean squares}
\newabbreviation{APA}{APA}					{affine projection algorithm}
\newabbreviation{NLMS}{NLMS}				{normalized LMS}
\newabbreviation{MMSE}{MMSE}				{minimum mean square error}
\newabbreviation{CMA}{CMA}					{Constant modulus algorithm}
\newabbreviation{RLS}{RLS}					{recursive least squares}
\newabbreviation{LS}{LS}					{least squares}
\newabbreviation{LO}{LO}					{local-oscillator}
\newabbreviation{CR}{CR}					{carrier-recovery}
\newabbreviation{ASIC}{ASIC}				{application-specific integrated circuits}
\newabbreviation{FIR}{FIR}					{finite impulse response}
\newabbreviation{DD-LMS}{DD-LMS}			{decision-directed least mean squares}
\newabbreviation{DD}{DD}					{decision-directed}
\newabbreviation{CS-DAC}{CS-DAC}			{current-steering DAC}
\newabbreviation{LSB}{LSB}					{least-significant bit}
\newabbreviation{MSB}{MSB}					{most-significant bit}
\newabbreviation{DNL}{DNL}					{differential non-linearity}
\newabbreviation{INL}{INL}					{integral non-linearity}
\newabbreviation{DGD}{DGD}					{differential group delay}
\newabbreviation{FFT}{FFT}					{fast-Fourier transform}
\newabbreviation{IFFT}{IFFT}				{inverse fast-Fourier transform}
\newabbreviation{DFT}{DFT}					{discrete Fourier transform}
\newabbreviation{IDFT}{IDFT}				{inverse discrete Fourier transform}
\newabbreviation{FT}{FT}					{Fourier transform}
\newabbreviation{MSE}{MSE}					{mean square error}
\newabbreviation{HD}{HD}					{hard decision}
\newabbreviation{SD}{SD}					{soft decision}
\newabbreviation{LDPC}{LDPC}				{low density parity check}
\newabbreviation{CW}{CW}					{continuous wave}
\newabbreviation{PBC}{PBC}					{polarization beam combiner}
\newabbreviation{MIMO}{MIMO}				{multiple-input and multiple-output}
\newabbreviation{OPGW}{OPGW}				{optical ground wire}
\newabbreviation{ZF}{ZF}					{zero-forcing}
\newabbreviation{CAZAC}{CAZAC}				{Constant amplitude zero auto-correlation}
\newabbreviation{CFO}{CFO}					{carrier frequency offset}
\newabbreviation{MA}{MA}					{moving average}
\newabbreviation{DE}{DE}					{differential evolution}
\newabbreviation{SA}{SA}					{simulated annealing}
\newabbreviation{DEM}{DEM}					{dynamic element matching}
\newabbreviation{LUT}{LUT}					{lookup table}
\newabbreviation{DP}{DP}					{dynamic programming}
\newabbreviation{DPC}{DPC}					{digital pre-compensation}
\newabbreviation{NN}{NN}					{neural network}
\newabbreviation{MLSE}{MLSE}				{maximum–likelihood sequence estimation}
\newabbreviation{LE}{LE}					{linear equalizer}
\newabbreviation{DFE}{DFE}					{decision–feedback equalizer}
\newabbreviation{THP}{THP}					{Tomlinson-Harashima precoding}
\newabbreviation{HW}{HW}					{hardware}
\newabbreviation{PS}{PS}					{pilot sequence}
\newabbreviation{SW-LS}{SW-LS}				{sliding window least squares}
\newabbreviation{RD-Kalman}{RD-Kalman}      {radius-directed Kalman}		

\usepackage{caption}
\usepackage{subcaption}
\usepackage{graphicx,wrapfig,lipsum}
\usepackage{mathtools}
\usepackage{multirow}
\usepackage{amsmath}
\usepackage{bibentry}
\usepackage{xurl}

\DeclarePairedDelimiter\floor{\lfloor}{\rfloor}
\DeclareMathOperator{\tr}{tr}
\DeclareMathOperator*{\h}{^H}
\DeclareMathOperator{\transpo}{^T}

\DeclareMathOperator*{\argmin}{arg\,min}

\newcommand{\m}[1]{\mathbf{#1}}

\renewcommand{\u}[1]{\underline{#1}}

\begin{document}


\title{Pilot-Aided SOP Transient Tracking Improvement in Coherent Optical Modems}%


\author{Ramin~Babaee,\authormark{1,*} Shahab Oveis Gharan,\authormark{2} and Martin Bouchard\authormark{1}}


\address{\authormark{1} School of EECS, U. of Ottawa, Ottawa, ON  K1N 6N5, Canada\\
\authormark{2} Ciena Corp., Ottawa, ON K2K 0L1, Canada}

\email{\authormark{*}ramin.babaee@uottawa.ca} 

\maketitle                  


\begin{abstract}
We propose a feed-forward frequency-domain equalizer that can track fast \gls*{SOP} changes in the fiber. We use the pilot symbols that are inserted into the transmitted bursts to estimate the channel response and compensate for it.
\end{abstract}

\section{Introduction}
Recent studies have demonstrated a high correlation between mechanical vibrations and lighting strikes to fast \gls*{SOP} changes on the fiber \cite{1344108, 8385833}. The SOP angular velocity can reach 5.1 MRad/s during a lightning strike around an optical ground wire link \cite{Charlton:17}. The authors in \cite{6930727} proposed a frequency domain channel estimation and equalization scheme, which involves applying timing and frequency offset compensations to the received signal and extracting pilot symbols for channel estimation. However, the authors did not evaluate the performance in the presence of \gls*{PDL} which may degrade the performance considerably. The study in \cite{9844162} tackles the fast SOP transient tracking in the presence of PDL by combining least-squares estimation with a decision-directed sliding window technique. In \cite{Yang:15}, the authors propose a radius-directed linear Kalman filter for tracking fast SOP changes in the fiber. This algorithm operates on a symbol-by-symbol basis and is insensitive to phase noise and carrier frequency offset, but it does not support fast SOP tracking in the presence of \gls*{PMD} and PDL. Another study, \cite{Cui:18}, presents an extended Kalman filter for SOP tracking but does not consider PMD and PDL. In \cite{Zheng:18}, a window-split frequency domain non-linear Kalman filtering algorithm is presented for compensating fast SOP transients and large PMD. However, the study does not address PDL.

We propose a pilot-aided \gls*{FFEQ} where the channel estimation and compensation are performed in the frequency domain. We utilize the cross-correlation of the pilot sequence with the incoming signal to estimate the channel response. The estimated response undergoes windowing and averaging over multiple FFT blocks for noise suppression. A \gls*{MMSE} equalizer response is computed and applied to the received signal. The proposed equalizer can operate in the presence of PMD and PDL.

\section{System Model}

\begin{figure}
\vspace{-5ex}
\centering
\begin{minipage}{.5\textwidth}
  \centering
  \includegraphics[width=.9\linewidth]{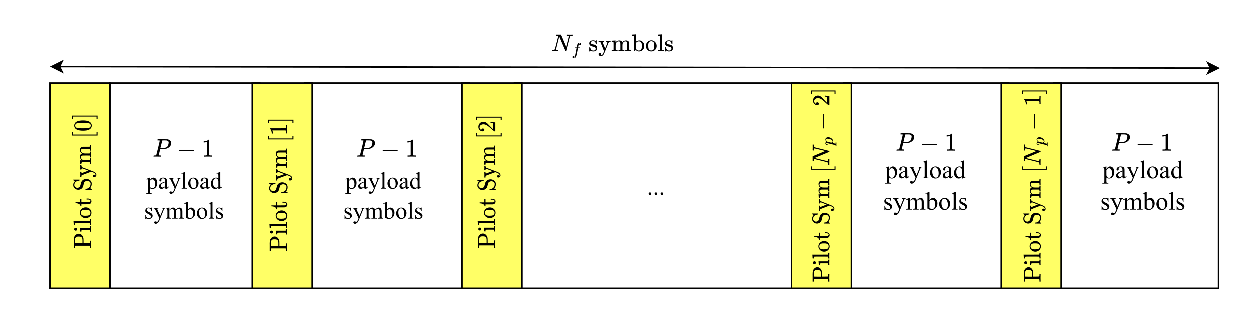}
  \captionof{figure}{Transmitted frame structure.}
  \label{fig_ffeq:frame}
\end{minipage}%
\begin{minipage}{.5\textwidth}
  \centering
  \includegraphics[width=.9\linewidth]{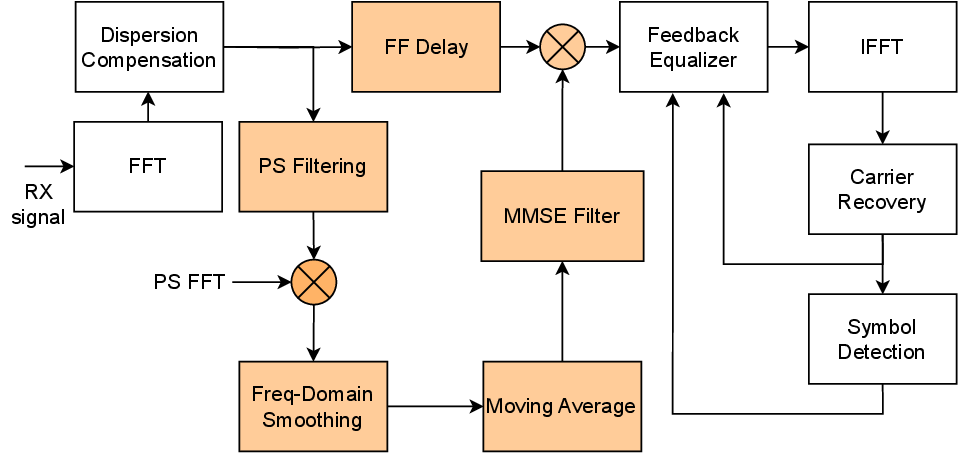}
  \captionof{figure}{System block diagram of the proposed frequency domain feed-forward equalizer. The \gls*{FFEQ} contribution is in orange.}
  \label{fig:FF}
\end{minipage}
\end{figure}

The dual-polarization received signal can be formulated as
\begin{equation}
r_x[n] = h_{xx}[n] * t_x[n] + h_{xy}[n] * t_y[n]  + n_x[n], \quad 
r_y[n] = h_{yx}[n] * t_x[n] + h_{yy}[n] * t_y[n]  + n_y[n],
\label{eq_ffeq:fiber_td}
\end{equation}
where $t_x[n]$ and $t_y[n]$ are the X and Y polarization components of the transmitted signal at time index $n$, and $n_x[n]$ and $n_y[n]$ are uncorrelated zero-mean white Gaussian ASE noise with a variance of $\sigma^2_n$. Signals $h_{xx}[n]$, $h_{xy}[n]$, $h_{yx}[n]$, and $h_{yy}[n]$ represent the time-varying channel impulse responses. The discrete frequency domain representation of the received signal is derived by applying an ${N_\text{FFT}}$-FFT operation to a block of symbols, i.e.,
\begin{equation}
\label{eq_ffeq:sys_model_dft}
\begin{bmatrix}
    R_x[f_i] \\
    R_y[f_i]
\end{bmatrix}
=
\begin{bmatrix}
    H_{xx}[f_i] & H_{xy}[f_i] \\
    H_{yx}[f_i] & H_{yy}[f_i] \\
\end{bmatrix}
\begin{bmatrix}
    T_x[f_i] \\
    T_y[f_i]
\end{bmatrix}
+ 
\begin{bmatrix}
    N_x[f_i] \\
    N_y[f_i]
\end{bmatrix}
\end{equation}
where the discrete output frequency is defined as $f_i = \frac{i f_s}{N_\text{FFT}}$ and $f_s$ is the sampling frequency and $0 \le i \le N_\text{FFT}-1$. We can split the FFT of the transmitted signals, i.e., $T_x[f_i]$ and $T_y[f_i]$, into two components, namely,
\begin{equation}
    T_x[f_i] = S_x[f_i] + M_x[f_i], \quad
    T_y[f_i] = S_y[f_i] + M_y[f_i],
\end{equation}
where $S_x[f_i]$ and $S_y[f_i]$ are the FFT of the windowed transmitted signals which only contain pilot symbols with payload symbols set to zero, and $M_x[f_i]$ and $M_y[f_i]$ are the FFT of the transmitted signals with the pilot symbols set to zero. We assume the transmitted frame contains $N_f$ symbols and the $N_p$ pilot symbols are distributed uniformly across the frame, i.e., there are $P-1$ payload symbols between two pilot symbols, where $P=N_f/N_p$. The frame structure is illustrated in Fig. \ref{fig_ffeq:frame}. Since the length of the FFT used to process the incoming signal is longer than the fiber channel response, after compensating for chromatic dispersion and group delay, we assume that the channel response is relatively constant over a narrow range of $N_c$ frequency bins. Eq. (\ref{eq_ffeq:sys_model_dft}) can be written in matrix form as
\begin{equation}
\m{R}_{N_c \times 2} = \m{S}_{N_c \times 2} \m{H}^{\transpo}_{2 \times 2} + \m{M}_{N_c \times 2} \m{H}^{\transpo}_{2 \times 2} + \m{N}_{N_c \times 2}.
\end{equation} 
where $\m{H}$ is a $2\times 2$ matrix representing the channel response for frequency bins $f_1$ to $f_{N_c}$. The least-squares estimation of channel response based on the \gls*{PS} is obtained as
\begin{equation}
\m{\hat{H}}^{\transpo}_\text{LS} 
= \argmin_{\m{\hat{H}}^{\transpo}} \tr \Big\{ (\m{R} - \m{S} \m{\hat{H}}^{\transpo}) (\m{R} - \m{S} \m{\hat{H}}^{\transpo})^\text{H} \Big\} 
 = \m{S^\dagger R},
\label{eq_ffeq:H_est}
\end{equation}
where $\m{S^\dagger} = (\m{S}\h \m{S})^{-1} \m{S}\h $ is the pseudo-inverse of $\m{S}$. Note that although payload symbols are independent of \gls*{PS} and their cross-correlation with \gls*{PS} is expected to vanish by doing enough averaging over many FFT blocks, they still impose performance impact by degrading the SNR of channel estimator, as the channel estimator aims to provide a fast tracking of channel changes. We propose applying a windowing mask to the RX signal to filter out the payload symbols to the greatest extent. However, due to channel linear impairments such as \gls*{PMD}, the pilot symbols are distorted and may not appear in the exact location. As a result, we apply a wide enough sinc pulse, defined as $\text{sinc}[Wn] = \frac{\sin{[\pi W n]}}{\pi W n}$ where $W$ is a constant, to the received symbols. We have
\begin{equation}
w_{s} [n] = \sum_{m=-\infty}^{+\infty} \text{sinc}[W(n-Pm)] 
= \text{sinc}[Wn] * \sum_{m=-\infty}^{+\infty}\delta[n-Pm]. 
\end{equation}
It can be shown that the \gls*{DFT} of $w_s[n]$ is given by
\begin{equation}
\label{eq:W_s}
W_s[f_i] = \frac{f_s}{PW} \sum_{k=-\floor{\frac{PW}{2}}}^{\floor{\frac{PW}{2}}} \delta[f_i-k\frac{f_s}{P}],
\end{equation}
which can be implemented using adders in the hardware.



In order to further diminish the contribution of additive noise to the estimated channel response, one can apply a time domain window to the estimated channel response. This can be accomplished by taking the IFFT of the estimated frequency response, windowing it in the time domain, and then bringing it back to the frequency domain. A \gls*{MA} over $N_\text{avg}$ consecutive FFT blocks is calculated for each element of the estimated channel response matrix. Note that the SNR improvement is proportional to $N_\text{avg}$. The tracking bandwidth of the filter drops as $\frac{1}{N_\text{avg}}$, dropping the SOP transient tracking capability of the circuit as the channel coherence time becomes smaller than $N_\text{avg}$ FFT blocks. Finally, an MMSE filter response \cite{sayed_adaptive_filtering} is calculated which is used for equalization of the received signal. The block diagram of the proposed solution is illustrated in Fig. \ref{fig:FF}. The \gls*{FF} delay in the figure is to compensate for the processing delay of the parallel path which calculates the \gls*{FFEQ} coefficients and is set to $N_\text{avg}/2$.

\section{Simulation Results}

We consider a QPSK modulation with QPSK pilot symbols. We apply \gls*{RRC} pulse shaping at the TX and RX. The \gls*{RRC} roll-off factor is set to 0.25. The distributed \gls*{PMD}/PDL fiber model consists of 20 first-order PDL and \gls*{DGD} segments with random Jones rotation. The SOP drift is simulated by a linear increase of rotation angles of the Jones matrix. The polarization rotation angular velocity shown in the figures is normalized by the baud rate and is in units of rad/sym. 

\begin{figure}
\centering
\begin{minipage}{.48\textwidth}
    \centering
    \footnotesize
    \includegraphics[width=.9\linewidth]{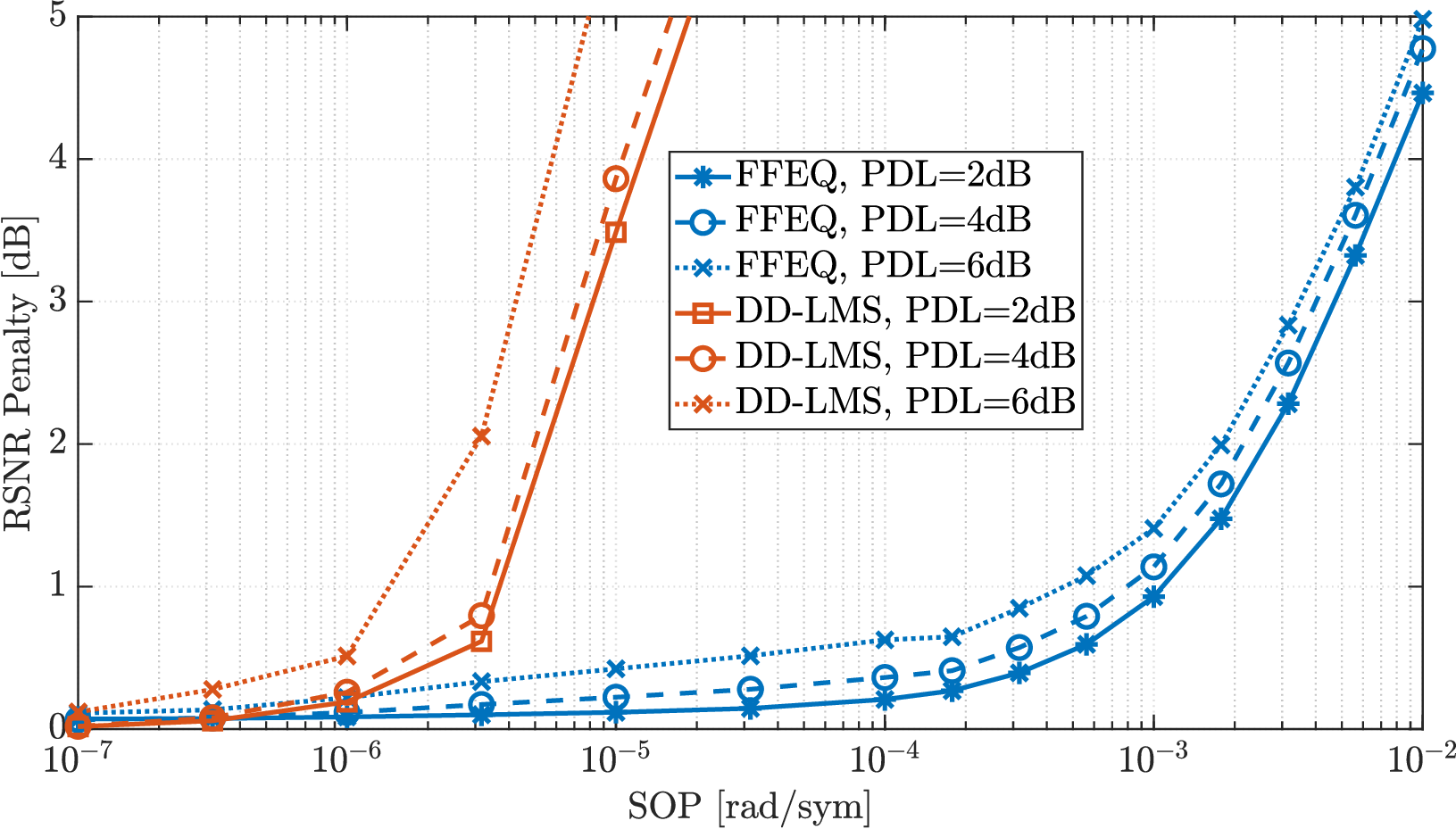}
    \captionof{figure}{Comparison of RSNR penalty versus SOP rotation rate for several values of PDL where channel SNR=$7$dB and PMD=0ps.}
    \label{fig:pdl_vs_sop}
\end{minipage}%
\hspace{2ex}
\begin{minipage}{.48\textwidth}
    \centering
    \footnotesize
    \includegraphics[width=.9\linewidth]{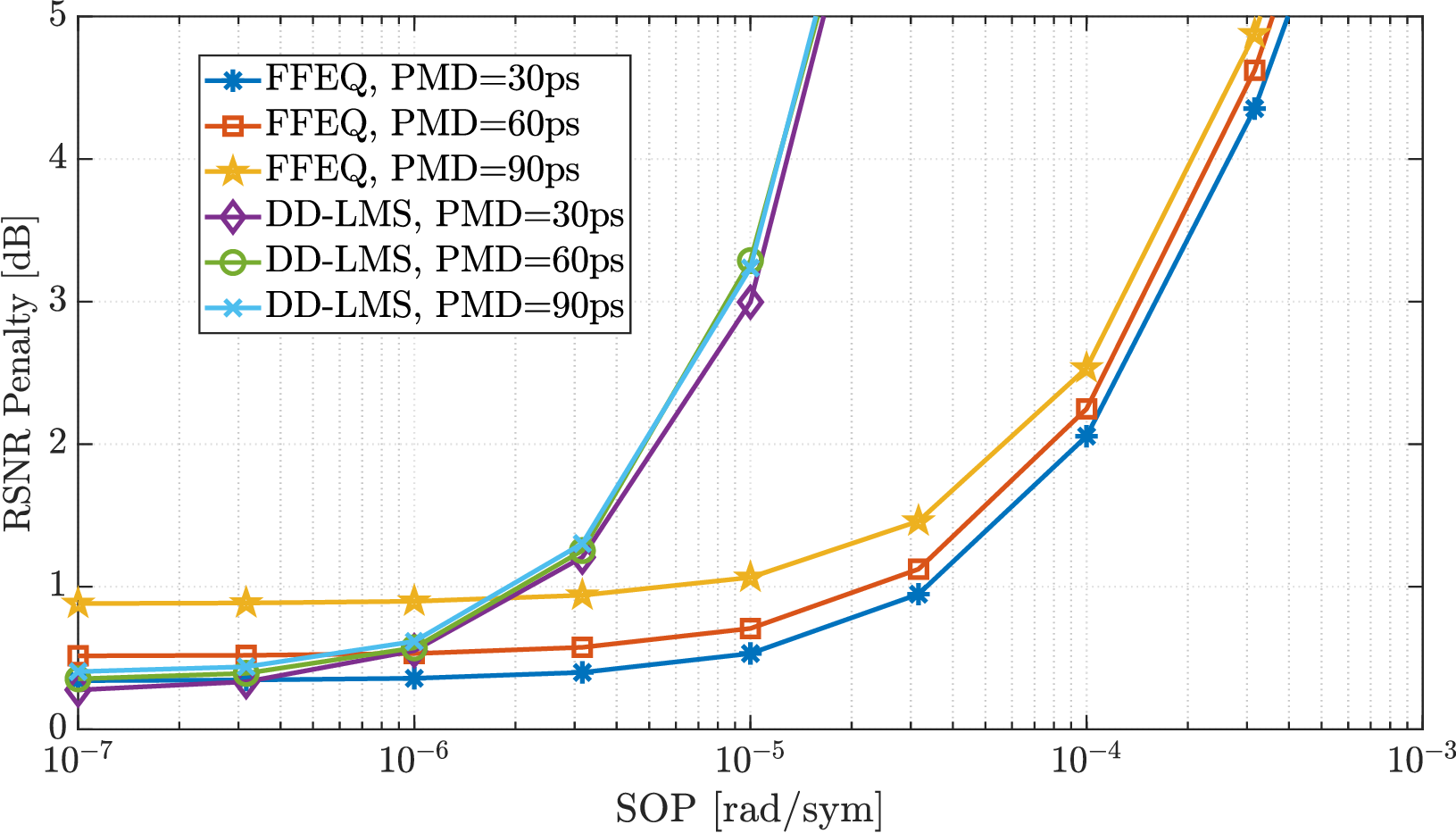}
    \captionof{figure}{RSNR penalty versus SOP rotation rate for several values of PMD where channel SNR=7dB and PDL=0dB.}
    \label{fig:rsnr_vs_dgd}
\end{minipage}
\end{figure}

The polarization drift tolerance of the \gls*{FFEQ} is compared against the \gls*{DD-LMS}. The step size of the \gls*{DD-LMS} is set to $2^{-4}$ which is the maximum stable gain corresponding to the highest tracking capability. Fig. \ref{fig:pdl_vs_sop} illustrates the polarization drift tolerance of the schemes for PDL=2/4/6dB, channel SNR=7dB, and no PMD. The $y-$axis is the \gls*{RSNR} penalty of the system where the penalty is calculated with respect to the case where the channel is known and there is no transient. The \gls*{FFEQ} provides a 100 times tracking improvement compared to the \gls*{DD-LMS}.

The effect of distributed PMD on the efficiency of the proposed equalizer is examined in Fig. \ref{fig:rsnr_vs_dgd}, where the RSNR penalty is plotted against SOP transient rate for PMD=30ps, 60ps, and 90ps. Parameters $W$ in Eq. (\ref{eq:W_s}) and $N_\text{avg}$ are set to 0.1 and 40, respectively, for the FFEQ. The \gls*{FFEQ} shows good performance up to 60ps of PMD and provides over 10 times drift tolerance improvement over the DD-LMS.

\section{Conclusion}
We proposed a frequency domain feed-forward adaptive equalizer that is capable of tracking very fast SOP rotation transients. Simulation results show excellent polarization drift equalization capability while being robust against fiber impairments such as high order \gls*{PMD} and \gls*{PDL}. The effectiveness of the proposed algorithm is compared against \gls*{DD-LMS}, demonstrating an improvement by an order of magnitude.

\bibliography{IEEEabrv,main}

\begin{thebibliography}{1}
\providecommand{\url}[1]{#1}
\csname url@samestyle\endcsname
\providecommand{\newblock}{\relax}
\providecommand{\bibinfo}[2]{#2}
\providecommand{\BIBentrySTDinterwordspacing}{\spaceskip=0pt\relax}
\providecommand{\BIBentryALTinterwordstretchfactor}{4}
\providecommand{\BIBentryALTinterwordspacing}{\spaceskip=\fontdimen2\font plus
\BIBentryALTinterwordstretchfactor\fontdimen3\font minus \fontdimen4\font\relax}
\providecommand{\BIBforeignlanguage}[2]{{%
\expandafter\ifx\csname l@#1\endcsname\relax
\typeout{** WARNING: IEEEtran.bst: No hyphenation pattern has been}%
\typeout{** loaded for the language `#1'. Using the pattern for}%
\typeout{** the default language instead.}%
\else
\language=\csname l@#1\endcsname
\fi
#2}}
\providecommand{\BIBdecl}{\relax}
\BIBdecl

\bibitem{1344108}
S.~M. {Pietralunga}, J.~{Colombelli}, A.~{Fellegara}, and M.~{Martinelli}, ``Fast polarization effects in optical aerial cables caused by lightning and impulse current,'' \emph{{IEEE} Photon. Technol. Lett.}, vol.~16, no.~11, pp. 2583--2585, Nov. 2004.

\bibitem{8385833}
F.~{Pittalà}, C.~{Stone}, D.~{Clark}, M.~{Kuschnerov}, C.~{Xie}, and A.~{Haddad}, ``Laboratory measurements of {SOP} transients due to lightning strikes on {OPGW} cables,'' in \emph{Proc. Opt. Fiber Commun. Conf. Expo.}, 2018, pp. 1--3.

\bibitem{Charlton:17}
D.~Charlton, S.~Clarke, D.~Doucet, M.~O'Sullivan, D.~L. Peterson, D.~Wilson, G.~Wellbrock, and M.~B\'{e}langer, ``Field measurements of {SOP} transients in {OPGW}, with time and location correlation to lightning strikes,'' \emph{Opt. Express}, vol.~25, no.~9, pp. 9689--9696, May 2017.

\bibitem{6930727}
C.~{Zhu}, A.~V. {Tran}, C.~C. {Do}, S.~{Chen}, T.~{Anderson}, and E.~{Skafidas}, ``Digital signal processing for training-aided coherent optical single-carrier frequency-domain equalization systems,'' \emph{J. Lightw. Technol.}, vol.~32, no.~24, pp. 4712--4722, Dec. 2014.

\bibitem{9844162}
M.~Farsi, C.~Häger, M.~Karlsson, and E.~Agrell, ``Polarization tracking in the presence of {PDL} and fast temporal drift,'' \emph{J. Lightw. Technol.}, vol.~40, no.~19, pp. 6408--6416, 2022.

\bibitem{Yang:15}
Y.~Yang, G.~Cao, K.~Zhong, X.~Zhou, Y.~Yao, A.~P.~T. Lau, and C.~Lu, ``Fast polarization-state tracking scheme based on radius-directed linear {Kalman} filter,'' \emph{Opt. Express}, vol.~23, no.~15, pp. 19\,673--19\,680, July 2015.

\bibitem{Cui:18}
N.~Cui, X.~Zhang, Z.~Zheng, H.~Xu, W.~Zhang, X.~Tang, L.~Xi, Y.~Fang, and L.~Li, ``Two-parameter-{SOP} and three-parameter-{RSOP} fiber channels: problem and solution for polarization demultiplexing using {Stokes} space,'' \emph{Opt. Express}, vol.~26, no.~16, pp. 21\,170--21\,183, Aug. 2018.

\bibitem{Zheng:18}
Z.~Zheng, N.~Cui, H.~Xu, X.~Zhang, W.~Zhang, L.~Xi, Y.~Fang, and L.~Li, ``Window-split structured frequency domain kalman equalization scheme for large {PMD} and ultra-fast {RSOP} in an optical coherent {PDM-QPSK} system,'' \emph{Opt. Express}, vol.~26, no.~6, pp. 7211--7226, Mar. 2018.

\bibitem{sayed_adaptive_filtering}
A.~H. Sayed, \emph{Adaptive Filters}.\hskip 1em plus 0.5em minus 0.4em\relax Wiley-IEEE Press, 2008.

\end{thebibliography}
\bibliographystyle{IEEEtran}
\end{document}